# The Language of Open Peer Review: A Longitudinal Stylometric Analysis of Reviewer Identity and Post-publication Impact

Pablo Dorta-González [a,*], Alejandro Rodriguez-Caro [b], María Isabel Dorta-González [c]

[a] Institute of Tourism and Sustainable Economic Development (TIDES), Campus de Tafira, University of Las Palmas de Gran Canaria, 35017 Las Palmas de Gran Canaria, Spain ORCID: http://orcid.org/0000-0003-0494-2903

[b] Department of Quantitative Methods in Economics and Management, Campus de Tafira, University of Las Palmas de Gran Canaria, 35017 Las Palmas de Gran Canaria, Spain; alejandro.rodriguez@ulpgc.es; ORCID: 0000-0002-8080-3094

[c] Department of Computer and Systems Engineering, Avenida Astrofísico Francisco Sánchez s/n, University of La Laguna, 38271 La Laguna, Spain; isadorta@ull.edu.es; ORCID: 0000-0002-7217-9121

* Correspondence: pablo.dorta@ulpgc.es

## Abstract

Open Peer Review is essential to Open Science, but it is still unclear how reviewer identity disclosure affects evaluative language, how it changes over time, and what happens after publication. We examine every peer-reviewed report that BMC Medicine publishes between 2003 and 2025. We employ longitudinal, regression, and mixed-effects models to characterise reviews across eight linguistic dimensions (such as sentiment, diplomacy, depth, and readability) using computational stylometry and natural language processing. The findings show that reviewer identification has little influence on language use. Although authorial commitment and positive sentiment are marginally higher in signed reviews, these differences vanish when manuscript-level heterogeneity is considered. Linguistic changes are driven by revision dynamics rather than reviewer transparency, as evidenced by the strikingly identical trajectories across signed and anonymous reviews throughout revision rounds. Longer, more tactful, and syntactically simpler reviews at the manuscript level have a little positive correlation with later scholarly attention. Reviews grew lengthier, more optimistic, and more tactful throughout the course of the 23 years, but readability stayed constant. All things considered, reviewer transparency can be put into practice without significantly changing reviewer discourse or evaluation quality.

## Statements and Declarations

The authors declare that this research received no specific grant from any funding agency in the public, commercial, or not-for-profit sectors.

During the preparation of this manuscript, artificial intelligence (AI)-based tools were used exclusively to support language revision and improve readability and clarity. AI assistance was limited to linguistic refinement, with no involvement in the generation of scientific content, data analysis, interpretation of results, or formulation of conclusions. The authors take full responsibility for the accuracy, originality, and integrity of the work presented.

# 1. Introduction

## 1.1. The Transition toward Open Peer Review

Peer review remains a central mechanism of quality assurance in scholarly communication, although its effectiveness, transparency, and potential biases have been widely debated (Bornmann, 2011; Tennant et al., 2017). Traditional single- and double-blind models protect reviewer anonymity, whereas Open Peer Review (OPR) seeks to increase transparency, accountability, and recognition of reviewing contributions (Smith, 2006; Ross-Hellauer, 2017).

Proponents of anonymous evaluation argue that obscuring reviewer identities shields referees from academic retaliation, mitigates hierarchical intimidation, and encourages candid, unsparing criticism (Spier, 2002; Bianchi & Squazzoni, 2022). However, this closed model has faced escalating scrutiny from the scientometric community for limiting reviewer accountability, fostering systemic biases, reducing recognition for reviewing labour, and transforming a critical evaluative dialogue into an opaque black box (Lee et al., 2013; Dondio et al., 2019).

The broader transition toward Open Science has catalyzed a structural reimagining of scientific evaluation, leading to the institutionalization of Open Peer Review (OPR). OPR encompasses a heterogeneous set of transparency-oriented practices rather than a single standardized model. Within this broader framework, two principles have emerged as its defining components: the identification of reviewers through the disclosure of their names and the public availability of review reports accompanying accepted manuscripts (Ross-Hellauer, 2017; Wolfram et al., 2020; Choi et al., 2026). Among these, identity disclosure—whether mandatory or voluntary—remains the most contentious dimension, influenced by complex journal and disciplinary factors (Thelwall, 2022; He et al., 2023). Advocates of open peer review argue that disclosing reviewer identities promotes more civil and constructive feedback while increasing reviewer accountability (Godlee et al., 1998; Schmidt et al., 2018). Conversely, critics warn that removing anonymity may compromise critical independence, inducing linguistic deference and self-censorship, particularly when early-career researchers evaluate senior colleagues or work within closely connected scholarly communities (van Rooyen et al., 1999; Rodríguez-Bravo et al., 2017; Ross-Hellauer et al., 2017).

Peer review has also been questioned in previous research regarding its ability to identify research that will ultimately have high scientific impact. For instance, Siler et al. (2015) showed that editorial and reviewer evaluations do not always pick the papers that eventually become the most highly cited. This distinction is important, because reviewer reports may contain linguistic information about manuscript characteristics and subsequent scholarly attention even when reviewers are not explicitly assessing future impact. Such evidence, and the investigation into whether transparency in the review process impacts citation outcomes (Ni et al., 2021), have resulted in increasing interest in alternative peer-review models that promote transparency, accountability, and the overall quality of evaluation.

Empirical evidence on the behavioural consequences of reviewer identity disclosure is mixed. Early randomised controlled trials found little or no effect of requiring reviewers to sign their reports on review quality or on editorial recommendations (Godlee et al., 1998; van Rooyen et al., 1999). By contrast, observational studies have indicated that signed reviews tend to be longer and more positive or polite than anonymous reports (Nobarany & Booth, 2015; Bravo et al., 2019). These differences do not necessarily mean that identity disclosure changes reviewer behaviour, as reviewers may choose to sign their reports based on manuscript characteristics, their relationship with the authors or their willingness to accept public attribution. Moreover, Open Peer Review does not mean just one thing: transparency has two different facets of making reports public and disclosing reviewer identities (Ross-Hellauer, 2017; Wolfram et al., 2020). So, empirical studies need to distinguish between the publication of review reports, the editorial policy regarding identity disclosure, and the individual decision of reviewers to sign their reports.

Most empirical research on peer review has traditionally focused on administrative outcomes rather than on the linguistic content of review reports. Studies have primarily examined editorial decisions, reviewer recommendations, acceptance rates, review duration, and post-publication citation impact to evaluate the effectiveness and reliability of peer review (Jefferson et al., 2002; Bornmann, 2011; Siler et al., 2015). Recent advancements in natural language processing (NLP) and text mining have made it possible to systematically analyze the textual content of review reports—ranging from sentiment dynamics and politeness strategies to critical balance and lexical features (Falk Delgado et al., 2019; Superchi et al., 2019; Buljan et al., 2020; Thelwall et al., 2020; Oviedo-García, 2024).

## 1.2. Gaps in the Literature: Post-Publication Impact and Longitudinal Dynamics

Within the existing scientometric literature, two critical analytical gaps persist. First, the relationship between the linguistic architecture of peer-review reports and the subsequent post-publication impact of evaluated manuscripts remains largely unexplored. While peer reviewers are not formally tasked with predicting future citation metrics, their evaluative discourse inherently reflects latent assessments of methodological rigor, novelty, and community relevance (Teplitskiy & Bakanic, 2016; Teplitskiy et al., 2018). Just as textual readability and linguistic clarity have been shown to correlate with citation impact in scientific publications (Ante, 2022), the structural and sentiment features of review reports may carry crucial signals regarding an article's future reception.

Second, existing empirical evidence remains temporally fragmented. Most studies examine peer review over relatively short observational periods or around specific editorial interventions, limiting the ability to investigate long-term changes in reviewing practices (Bravo et al., 2019; Wolfram et al., 2020). Although open peer review has expanded progressively over the past two decades, longitudinal investigations tracking the evolution of review language across extended time spans remain scarce. Consequently, there is still limited empirical evidence to distinguish enduring cultural shifts in scientific evaluation from policy interventions or reviewer identity effects.

## 1.3. Empirical Setting and Objectives

This study addresses these gaps by deploying a multi-level informetric and stylometric framework on the complete corpus of openly available peer-review reports published by BMC Medicine between 2003 and 2025 (peer review reports from more than 5,000 published articles). The editorial policy change implemented by BMC Medicine in May 2020 provides an informative institutional breakpoint for examining the evolution of Open Peer Review practices. From the journal's launch until May 2020, reviewer identity disclosure was required for published review reports, whereas the subsequent policy allowed reviewers to decide voluntarily whether to reveal their identities while maintaining public access to review reports. However, the policy change should not be interpreted as a natural experiment that independently identifies the causal effect of signing, since editorial policy, calendar time, and actual reviewer disclosure are closely related. We therefore distinguish three dimensions throughout the analysis: the prevailing editorial policy, the observed disclosure status of individual reports, and temporal changes in reviewer language.

To operationalise evaluative discourse, we rely on computational stylometry and natural language processing (NLP) models to capture eight complementary linguistic dimensions: sentiment polarity (SENT), diplomatic language (DI), critical balance (CBI), reviewer commitment (RCI), report length (WC), structural depth (RDI), lexical diversity (TTR), and syntactic readability (LIX).

This study has four complementary objectives, namely:

1. Cross-sectional comparison: To explore linguistic differences between signed and anonymous peer-review reports across a range of stylistic and sentiment dimensions.
2. Longitudinal assessment: To examine change in reviewer language across the review process by comparing the initial and final review reports for the same manuscript.

3. Impact after publication: To assess whether the linguistic features of peer-review reports are associated with the subsequent academic and social impact of the corresponding articles, and whether these associations differ according to the disclosure of reviewer identities.
4. Temporal evolution: To characterize long-term trends in the language of open peer-review reports between 2003 and 2025, distinguishing gradual changes in reviewing practices from the effects of editorial policy and reviewer identity disclosure.

This study contributes to the scientometric literature in three main ways. First, it examines reviewer identity disclosure through a multidimensional analysis of review language, moving beyond conventional indicators such as report length, recommendation decisions, and publication outcomes. Second, it combines cross-sectional comparisons with longitudinal evidence from successive review rounds and repeated observations of individual reviewers, allowing manuscript-level and reviewer-level sources of variation to be considered. Third, it explores whether linguistic characteristics of peer-review reports are associated with the subsequent scholarly attention received by published articles. These contributions provide empirical evidence that can help journal editors and scholarly publishers assess the implications of different OPR configurations. In particular, they help distinguish the effects of publicly attributing reviews from broader changes in editorial practices and reviewing culture. The findings may also inform the development of transparent and reproducible text-based indicators for monitoring peer-review practices, although such indicators should complement rather than replace qualitative assessment.

# 2. Materials and Methods

## 2.1. Data

The empirical analysis is based on a systematically assembled corpus of publicly accessible peer-review histories associated with articles published by BMC Medicine between 2003 and 2025. These histories include reviewer reports and, where available, reviewer identities, author responses, and editorial decisions. The dataset covers published articles for which peer-review histories were publicly accessible at the time of data collection. It therefore does not represent all manuscripts submitted to the journal, since rejected submissions, withdrawn manuscripts, and other review records without publicly accessible histories are not included.

During the study period, the journal operated under two distinct peer-review policies. From its launch in 2003 until May 2020, BMC Medicine implemented a mandatory Open Peer Review model in which reviewers were required to disclose their identities whenever their reports were published alongside accepted articles. In May 2020, Springer Nature replaced this policy with a transparent peer review model, maintaining public access to review reports while allowing reviewers to decide voluntarily whether to reveal their identities.

Reviewer identity was identified using two complementary sources of information: the text of the published review reports and the signature-status field in the original dataset. The location and presentation of reviewer names varied across report formats over time. Specifically, in reports published between 2003 and 2006, the reviewer's name appears before the label "Reviewer:"; between 2007 and 2019, it appears after this label; and from 2020 onwards, it is displayed at the beginning of the report when the reviewer voluntarily discloses their identity. We therefore applied format-specific extraction rules and cross-checked the extracted names against the signature field in the original dataset.

Across the complete dataset of 19,492 reviewer reports, 9,634 (49.4%) were classified as signed and 9,858 (50.6%) as anonymous according to the original signature-status information. A reviewer name could be retrieved directly from the report text for 8,800 of the 9,634 reports classified as signed. The remaining 834 reports were recorded as signed in the original dataset, but no reviewer name could be recovered from their text. These cases were concentrated in 2022 ($n = 308$), 2023 ($n = 312$), and 2024 ($n = 212$), with two additional cases in 2025.

Accordingly, the 834 records should be interpreted as signed reports for which textual identification was unsuccessful, rather than as reports whose signature status was inferred from the journal's editorial policy. Their classification was retained from the signature-status field in the original dataset.

For clarity, the analytical samples used throughout the study refer to different observational units and selection criteria. The complete dataset comprises 19,492 reviewer reports covering the period 2003–2025. Within this dataset, 8,800 reports were classified as signed and contained reviewer names that could be retrieved directly from the report text. This figure refers to the entire study period and is not the sample size used in the descriptive analysis of recent disclosure practices.

The descriptive analysis of reviewer transparency focuses on the first five complete calendar years following the introduction of voluntary reviewer identity disclosure in May 2020 (2021–2025). The transitional year 2020 was excluded to provide a consistent observation window under the voluntary disclosure policy. Following the exclusion of truncated records and reports lacking processable textual information, this sample comprised 8,844 valid review reports, including 7,368 anonymous (83.31%) and 1,476 signed reports (16.69%). These observations were used to characterize the distribution of review rounds and the annual frequency of voluntary reviewer identification (Tables 2 and 3).

The remaining analyses use different analytical samples depending on their specific objectives. Cross-sectional comparisons are conducted at the report level; analyses of post-publication impact are conducted at the manuscript level using the first review report associated with each article; longitudinal analyses use reviewer–manuscript pairs with multiple review rounds; and reviewer-level mixed-effects models require reports with identifiable reviewer records. Consequently, sample sizes vary across analytical stages and should be interpreted in relation to their respective units of analysis and data availability.

## 2.2. Methodology

**Table 1** summarizes the sample sizes, analytical techniques, and reference tables across the descriptive analyses and each research objective.

The empirical analysis was conducted in five complementary stages designed to examine the relationship between reviewer identity, linguistic characteristics of peer-review reports, and the subsequent impact of published articles.

First, descriptive and inferential analyses were performed to compare the linguistic characteristics of signed and anonymous review reports. Differences in the eight stylometric indicators were evaluated using Welch's t-tests, which do not assume equality of variances between groups. Because the large sample size increases the likelihood of obtaining statistically significant results for small differences, Cohen's d was also computed to quantify the magnitude of the observed effects.

Second, the relationship between review language and post-publication impact was investigated at the manuscript level. Published articles were classified according to two primary indicators of subsequent scholarly attention: citation counts and Mendeley readership. Citation counts were used to capture formal scholarly impact, whereas Mendeley readership provided a complementary measure of academic readership. The Altmetric Attention Score (AAS) was retained as an exploratory indicator of online attention rather than as a direct measure of scientific impact, given its heterogeneous composition and sensitivity to platform-specific coverage. The first review report associated with each manuscript was then used to compare the linguistic characteristics of manuscripts belonging to the highest (Q4) and lowest (Q1) impact quartiles using Welch's t-tests and Cohen's d.

Third, multivariable linear regression models were estimated to determine whether the associations identified in the descriptive analyses remained after controlling for potential confounding factors. Separate models were fitted for each stylometric variable as the dependent variable, using the logarithm of Mendeley readership and the Altmetric Attention Score as the principal explanatory variables. Citation counts were not included simultaneously because of their strong correlation with Mendeley readership, thereby avoiding multicollinearity. Additional covariates included review length, the proportion of signed reviewers associated with each manuscript, funding status, publication year, and other manuscript characteristics described in the previous section.

Fourth, interaction models were estimated to evaluate whether reviewer identity moderated the relationship between review language and subsequent scientific attention. These models incorporated an interaction term between the logarithm of Mendeley readership and a binary indicator identifying manuscripts for which the majority of reviewers publicly disclosed their identities. Statistically significant interaction coefficients indicate that the association between linguistic characteristics and post-publication impact differs according to the transparency regime under which the reviews were produced.

Finally, long-term temporal trends were examined using linear regression models estimated on the complete series of signed review reports published between 2003 and 2025. Publication year, centred on the sample mean, was included as the principal explanatory variable, while funding status was incorporated as a control variable. These models were used to assess whether the linguistic characteristics of signed peer-review reports evolved systematically over more than two decades of editorial practice.

All statistical analyses were performed using Stata 18. Statistical significance was evaluated at the 5% level. Throughout the study, statistical significance was interpreted jointly with standardized effect sizes and coefficients of determination in order to distinguish statistically detectable differences from substantively meaningful effects.

## 2.3. Stylometric and Linguistic Variables

To characterize the linguistic architecture of the evaluative discourse, each peer-review report was operationalized using eight quantitative variables. These metrics capture complementary dimensions of affective sentiment, pragmatic mitigation, evaluative balance, reviewer engagement, effort, and syntactic complexity. All indicators were computed using automated natural language processing (NLP) pipelines and domain-specific lexicon matching.

To prevent division-by-zero anomalies and ensure distributional stability when syntactic or evaluative categories were absent in shorter reports, Laplace (add-one) smoothing was systematically applied to all ratio-based indices (DI, CBI, and RCI). This mathematical adjustment adds 1 to both the numerator and denominator. This adjustment prevents undefined ratios when a category has zero occurrences. However, the influence of add-one smoothing is greater for shorter reports, where small frequency counts are more sensitive to the adjustment. This issue is considered when interpreting the corresponding linguistic indicators, and sensitivity analyses are used where appropriate.

**2.3.1. Sentiment Polarity (SENT):** The global affective orientation of each review report was quantified using a sentiment model, yielding a continuous polarity score. Higher positive values reflect a supportive and encouraging tone, whereas lower values denote critical or adverse evaluation.

**2.3.2. Diplomacy Index (DI):** The degree of pragmatic mitigation was evaluated by contrasting the frequency of hedging expressions ($N_{hedging}$, e.g., may, perhaps, might suggest) with assertive booster expressions ($N_{boosters}$, e.g., clearly, must, demonstrate), formulated with Laplace smoothing as:

$$DI = ( N_{hedging} + 1 ) / ( N_{boosters} + 1 )$$

Values exceeding 1 indicate a cautious, polite, and mitigated evaluative style, whereas values below 1 reflect direct, assertive discourse.

**2.3.3. Critical Balance Index (CBI):** The evaluative equilibrium of the review was quantified by contrasting terms of positive appraisal ($N_{praise}$) against expressions denoting methodological, theoretical, or structural weaknesses ($N_{criticism}$), formulated with Laplace smoothing as:

$$CBI = ( N_{praise} + 1 ) / ( N_{criticism} + 1 )$$

**2.3.4. Reviewer Commitment Index (RCI):** Reviewer engagement and evaluative ownership were measured by contrasting explicit first-person self-references ($N_{first\text{-}person}$, e.g., I, my, we) with impersonal or directive prescriptive constructions ($N_{directives}$, e.g., the authors should, it is required), formulated with Laplace smoothing as:

$$RCI = ( N_{first\text{-}person} + 1 ) / ( N_{directives} + 1 )$$

**2.3.5. Word Count (WC):** Review length measured as the absolute number of words within the main body of the review report, was used as a proxy for the amount of feedback provided by reviewers

**2.3.6. Review Depth Index (RDI):** Approximated by the density of localized, explicit references to structural components of the manuscript ($N_{structural}$, e.g., sections, equations, specific tables, figures, or page numbers), normalized by the review length:

$$RDI = N_{structural} / WC$$

**2.3.7. Lexical Diversity (TTR):** Quantified via the Type–Token Ratio to assess vocabulary richness and lexical variation:

$$TTR = N_{types} / WC$$

where $N_{types}$ represents the number of unique vocabulary items.

**2.3.8. Readability (LIX):** Text readability was assessed using the Läsbarhetsindex (LIX), a widely used readability measure that combines average sentence length and the proportion of long words (more than six characters). Higher LIX scores indicate greater linguistic complexity and lower readability, whereas lower scores correspond to simpler and more easily readable text.

In the context of biomedical peer-review reports, LIX should be interpreted with caution because the presence of specialized medical and scientific terminology may increase the proportion of long words independently of sentence structure or overall writing quality. Consequently, LIX is treated as a general textual readability indicator rather than a direct measure of syntactic complexity or linguistic competence.

# 3. Results

## 3.1. Characterization of the Review Corpus and Transparency Dynamics (2021–2025)

Computational analysis of the peer-review ecosystem of BMC Medicine enabled an empirical characterization of evaluative behaviour across different disclosure regimes. Following a filtering protocol that excluded truncated records or entries lacking processable text, the final corpus for the recent five-year period (2021–2025) comprised 8,844 valid review reports. An examination of longitudinal reviewer behaviour revealed remarkable consistency in disclosure choices: across the entire dataset, only a single instance was identified in which a reviewer altered their signature decision between successive evaluation rounds of the same manuscript.

The operational breakdown of review rounds per reviewer–manuscript pair (**Table 2**) appears to reflect a relatively streamlined editorial workflow: nearly one-third of evaluations (31.76%) concluded after a single round, and more than half (56.17%) were resolved in exactly two rounds. Extended iterations involving three or more rounds represented a marginal fraction of the corpus (12.06% combined).

Temporal analysis of voluntary signature adoption over this period (**Table 3**) demonstrates a steady, progressive shift toward transparency in scientific evaluation. Although the overall signing rate averaged 16.69% across the five-year window, following a minor contraction in 2022 (13.84%), the proportion of signed review reports exhibited a linear upward trajectory, reaching a peak transparency rate of 23.10% in 2025.

## 3.2. Cross-Sectional Stylometric Analysis: The Effect of Reviewer Identity on Initial Reports

To determine whether public identification alters the linguistic architecture of evaluative discourse, a cross-sectional stylometric comparison was conducted on first-round review reports ($N = 5,637$, comprising 4,622 anonymous and 1,015 signed evaluations). Because Levene’s test indicated significant heteroscedasticity across key structural metrics, including word count ($p = 0.0016$) and sentiment polarity ($p < 0.0001$), asymptotic Welch’s t-tests were prioritized for inferential comparison, supplemented by Cohen’s d to quantify standardized effect sizes (**Table 4**).

The empirical results demonstrate that reviewer signature does not induce substantial structural or rhetorical transformations. Six of the eight linguistic dimensions examined exhibited no statistically detectable differences. Anonymous and signed reports were quantitatively equivalent regarding overall length (WC; $p = 0.3972$), structural specificity (RDI; $p = 0.5324$), lexical richness (TTR; $p = 0.2289$), pragmatic hedging and diplomacy (DI; $p = 0.2353$), and the ratio of praise to criticism (CBI; $p = 0.1245$). A marginal tendency toward higher syntactic complexity in signed reviews (LIX) failed to reach statistical significance under robust non-parametric testing ($p = 0.0597$).

Statistically significant divergence was observed in only two socio-affective dimensions: sentiment (SENT) and reviewer commitment (RCI). Signed reports displayed a slightly more positive affective tone (0.6745 vs. 0.6163; $p = 0.0049$) and manifested a higher degree of authorial ownership (1.0668 vs. 1.0320; $p = 0.0087$), characterized by a greater reliance on first-person grammatical constructions rather than impersonal directives. However, an evaluation of standardized effect sizes revealed that both differences ($d = -0.0935$ and $d = -0.0945$, respectively) fall well within the range of practically negligible effects ( $|d| < 0.10$ ). Consequently, from a macro-level informetric perspective, evaluative discourse under open peer review operates in a functionally equivalent manner to traditional anonymous peer review.

## 3.3. Longitudinal Dynamics of Revision: Trajectory Analysis Across Review Rounds

To examine how evaluative language evolves as manuscripts undergo serial revision, a longitudinal sub-sample of complete multi-round trajectories ($N = 2,828$ pairs, comprising 2,406 anonymous and 422 signed sequences) was analyzed. The estimation of net longitudinal change ($\Delta$ = Final Round - First Round) across both disclosure regimes is detailed in **Table 5**.

The iterative review cycle imposes a powerful rhetorical convergence and textual compression that overrides the influence of disclosure policies. Both anonymous and signed sub-groups exhibited substantial reductions in review length as manuscripts progressed: anonymous reviewers shortened their final reports by an average of 389 words, whereas signed reviewers contracted theirs by 439 words ($p < 0.0001$). Meanwhile, the polarity of sentiment (SENT) increased sharply in both cohorts when the manuscripts neared acceptance ($\Delta = +0.0891$ and $\Delta = +0.0755$, respectively), there was a reduction in critical terminology in the overall balance (CBI;

$\Delta$ approx -0.15) and the need for diplomatic mitigation was significantly reduced (DI; $\Delta$ approx -0.88). Final round reports are shorter and relate to specific technical verifications, so lexical diversity was increased accordingly (TTR; $\Delta$ approx +0.14).

Comparative trajectory analysis confirmed an absence of identity-driven behavioural heterogeneity across the vast majority of variables ($p > 0.30$ for SENT, DI, CBI, RCI, RDI, and TTR). Although statistically significant differences emerged regarding the differential magnitude of word count reduction ($t = 2.64$; $p = 0.0085$)—with signed reviewers compressing their final evaluations slightly more aggressively—and a progressive reduction in LIX readability ($p = 0.0097$), the associated effect sizes were negligible in both instances ($d = 0.1589$ and $d = 0.1336$, respectively). Rhetorical evolution across rounds is governed almost exclusively by the internal dialectic of scientific consensus and manuscript refinement, regardless of reviewer transparency.

## 3.4. Controlling for Selection Bias via Intra-Article Fixed-Effects Specifications

To test whether the minor elevations observed in sentiment and commitment among signed reviews resulted from pre-existing selection bias—specifically, the tendency of reviewers to sign reports for manuscripts of higher baseline quality or lower scientific controversy—linear regression models incorporating intra-article fixed effects at the DOI level were estimated (**Table 6**). The design explicitly controls for manuscript-level heterogeneity by restricting the comparison to reports generated within the same review cycle and referring to identical articles. In this paired framework, anonymous and signed evaluations are contrasted against a common manuscript-specific baseline, allowing the analysis to capture differences attributable to reviewer disclosure while holding constant the characteristics of the work being assessed ($N = 2,051$ reports across 716 paired manuscripts).

When unobserved manuscript heterogeneity was controlled through DOI fixed effects, the apparent signature effect largely disappeared. The weak associations observed in the pooled OLS models for sentiment ($p = 0.0670$) and commitment ($p = 0.0835$) were attenuated and no longer statistically significant in the fixed-effects specifications ($p = 0.0838$ and $p = 0.3403$, respectively). This pattern suggests that the small linguistic differences observed at the aggregate level are more likely to reflect manuscript-specific selection processes than behavioural changes associated with reviewer identity disclosure.

## 3.5. Reviewer-Level Variability and Mixed-Effects Modelling

To evaluate whether reviewing style represents an idiosyncratic, individual trait that persists across evaluations, linear mixed-effects models were fitted using Restricted Maximum Likelihood (REML). The Intraclass Correlation Coefficient (ICC) was estimated by assigning a random intercept to unique reviewer identifiers across a subsample of $N = 4,091$ reports generated by 3,564 distinct reviewers.

The multilevel model shows a strong authorial fingerprint that outweighs journal disclosure policies and manuscript-level characteristics. We found that reviewer commitment (RCI) had the highest individual persistence, with an ICC of 21.58% (95% CI: 15.36%–29.46%; Likelihood Ratio chi-square = 40.90, $p < 0.0001$). This suggests that more than one-fifth of the variance in taking an authorial versus prescriptive voice can be accounted for by reviewer identity.

Similarly, structural specificity (RDI; ICC = 15.45%, 95% CI: 9.51%–24.11%) and evaluative equilibrium (CBI; ICC = 15.43%, 95% CI: 9.47%–24.15%) demonstrated substantial reviewer-level variance (LR chi-square > 26, $p < 0.0001$). These findings suggest that individual reviewing style is relatively stable and may exert a greater influence on review language than reviewer identity disclosure.

## 3.6. Review Language as a Latent Indicator of Post-Publication Impact

To assess whether the linguistic characteristics of initial review reports correlate with post-publication visibility and impact, stylometric indicators from first-round evaluations were analyzed against three distinct impact metrics: Mendeley readership, the Altmetric Attention Score (AAS), and academic citation counts (**Table 7**). Welch's contrasts comparing the lowest (Q1) and highest (Q4) impact quartiles revealed that review length and syntactic accessibility act as robust indicators of subsequent dissemination.

Articles achieving the highest readership on Mendeley (Q4) received initial reviews that were significantly longer than those in the lowest quartile (521.86 vs. 428.50 words; $d = 0.366$, $p < 0.0001$), exhibited greater diplomatic hedging (DI; $d = 0.138$, $p = 0.0018$), and were syntactically more accessible, displaying lower lexical density (TTR; $d = -0.388$, $p < 0.0001$) and reduced syntactic impediment (LIX; 48.76 vs. 50.01; $d = -0.256$, $p < 0.0001$). The observed differences were most evident when manuscripts were compared according to Mendeley readership. In particular, manuscripts in the highest readership quartile tended to receive longer initial review reports, exhibited higher hedging-to-booster ratios, and displayed lower conventional TTR and LIX values. These findings suggest that certain characteristics of reviewer discourse are associated with subsequent patterns of scholarly readership. However, the associations were not equally consistent across citation and altmetric indicators, and should therefore be interpreted as exploratory relationships rather than evidence of a general linguistic profile associated with future scientific impact.

When these associations were tested with multivariate regression models controlling for structural covariates (see **Table 8**), log-transformed Mendeley readership had the strongest agreement with reviewer linguistic expenditure. Controlling for review length and manuscript-level signing proportions, highly read articles were associated with significantly higher positive sentiment (SENT; $\beta = 0.0217$, $p = 0.035$) and more balanced appraisal (CBI; $\beta = 0.0268$, $p = 0.015$) in the initial evaluations. Overall regression models were highly statistically significant ($p < 0.001$) because of review length and lexical density predictive power, but total explained variance was modest (R-square approx 6%). These results indicate that selected linguistic characteristics of peer-review reports are statistically associated with subsequent scholarly attention, although the explanatory power of the models is generally limited. Such associations should not be interpreted as evidence that reviewer language directly predicts article quality or future scientific impact. Rather, they suggest that the linguistic characteristics of review reports may reflect certain aspects of manuscript evaluation that are also associated with subsequent patterns of scholarly dissemination.

## 3.7. Moderating Effect of Reviewer Transparency on Post-Publication Impact

To determine whether open identity disclosure moderates the transmission of evaluative signals into post-publication impact, an interaction term combining the binary transparency regime (Majority Signed) and log-transformed Mendeley readership was introduced into the multivariate specification (**Table 9**).

Reviewer transparency did not exert a homogeneous influence across the full spectrum of linguistic features examined. Instead, the observed effects were confined primarily to dimensions reflecting the extent of evaluative elaboration and the degree of textual investment embedded in review reports. The interaction model revealed statistically significant positive associations for review length (WC; $\beta = 10.1030$, $p = 0.0104$), syntactic complexity (LIX; $\beta = 0.1519$, $p = 0.0330$), and critical balance (CBI; $\beta = 0.0159$, $p = 0.0491$), indicating that the disclosure of reviewer identity may condition the emergence of more developed and structurally complex forms of scholarly assessment.

The implications of these relationships are more nuanced than a simple shift in reviewing behaviour. The interaction models provide evidence that the association between Mendeley readership and selected linguistic characteristics varies according to the observed reviewer disclosure status. These associations were statistically significant for report length, LIX readability, and the praise-to-criticism ratio. However, the interaction coefficients do not establish that public attribution itself changes reviewer behaviour. Differences in signing decisions may also reflect self-selection and unobserved reviewer or manuscript characteristics. Consequently, these findings should be interpreted as conditional associations within the observed sample rather than as causal effects of identity disclosure.

## 3.8. Long-Term Diachronic Drift in Signed Review Reports (2003–2025)

Finally, longitudinal stylometric drift was evaluated across the historical corpus of $N = 5{,}247$ voluntary first-round signed review reports published over the journal's 23-year operational history, controlling for manuscript funding status (**Table 10**).

The longitudinal evidence spanning more than two decades reveals that the discourse of open peer review has not remained linguistically stable but has progressively adapted over time. Rather than reflecting a fixed communicative convention, review reports display a gradual restructuring of reviewer expression and engagement. Among the temporal patterns identified, the clearest change relates to the expansion of evaluative effort: reports increased systematically in length, with an average annual growth of 4.03 words per publication year ($p = 0.0003$). When considered cumulatively, this trend corresponds to an increase of nearly one hundred tokens compared with the review reports produced during the formative 2003–2005 period.

The expansion in textual effort was accompanied by a gradual modification in evaluative stance. Review discourse moved towards a more constructive and moderated rhetorical orientation, as reflected in sustained increases in overall sentiment (SENT; $\beta = 0.0185$, $p < 0.0001$), diplomatic hedging practices (DI; $\beta = 0.0310$, $p < 0.0001$), and the balance between positive and critical assessments (CBI; $\beta = 0.0107$, $p < 0.0001$). These patterns suggest that the evolution of open reviewing has involved not only greater textual investment but also a progressive adjustment in the manner through which criticism and approval are communicated.

Beyond the temporal trajectory itself, manuscript funding status represented an additional source of variation in review language. Funded manuscripts received evaluations that were substantially longer ($\beta = +50.70$ words, $p < 0.0001$) and exhibited a more favourable sentiment profile (SENT; $\beta = 0.0501$, $p = 0.0240$), indicating that characteristics associated with the research context may shape reviewer discourse independently of broader historical changes in open peer review.

Although the longitudinal models reached statistical significance for several outcomes, largely owing to the substantial sample size ($N = 5,247$), their explanatory power remained limited across all indicators ($R^2 \leq 0.0189$). In particular, readability (LIX) showed no significant association with either publication year or funding status, suggesting that syntactic complexity remained largely stable throughout the study period. Overall, these findings indicate a gradual shift toward longer, more positive, and more diplomatic review reports over time, while the underlying structural characteristics of review writing exhibited comparatively little change.

## 4. Conclusions

The results suggest that the linguistic characteristics of peer-review reports are more strongly associated with manuscript-specific and reviewer-specific factors than with the observed disclosure of reviewer identity. Although cross-sectional comparisons reveal small differences in sentiment and first-person language between signed and anonymous reports, these differences become statistically weaker when manuscript-level heterogeneity is controlled for. Similarly, changes in review language across successive rounds appear broadly comparable across the two disclosure groups. However, these findings should not be interpreted as evidence that identity disclosure has no behavioural effect, since signing decisions are voluntary only after May 2020 and may be influenced by unobserved reviewer characteristics and selection processes.

Subsequent scholarly readership and scientific impact display a distinct, if muted, connection to the linguistic texture of peer reports. Textually elaborate, diplomatically framed, and lexically rich reviews correlate with manuscripts that later achieve higher citation rates and broader visibility—yet these features lack predictive force. They are diagnostic, not causal. Certain linguistic characteristics of peer-review reports are associated with subsequent patterns of scholarly attention, particularly Mendeley readership and citation-based indicators. Nevertheless, these relationships explain only part of the observed variation and do not establish a causal or predictive relationship. Reviewer language should therefore be understood as a potential source of complementary information about the evaluation process, rather than as a direct indicator of intrinsic manuscript quality or future scientific impact.

A twenty-three-year perspective reveals a subtle cultural shift within peer-review rhetoric: reports have grown progressively longer, more encouraging, and increasingly diplomatic, even as their underlying structural complexity remains unchanged. This is evolution without transformation. The empirical trajectory indicates an incremental recalibration of reviewing etiquette—a shift toward constructive feedback that rigorously preserves the epistemic core through which scientific merit is adjudicated. Systemic openness, in effect, has softened reviewer posture without compromising evaluative substance.

Standard informetric metrics—editorial turn-around times, acceptance ratios, and recommendation binaries—offer only a superficial window into the peer-review process. Pairing computational linguistics with informetric methodologies bridges this analytical gap, enabling simultaneous multi-dimensional profiling of review discourse across massive text corpora. The utility of this approach lies in its transferability. The methodology adapts easily across distinct disciplinary domains, editorial cultures, and alternative peer-review architectures, broadening the toolkit available for mapping scholarly evaluation.

These findings must be contextualized within explicit empirical boundaries. Because the dataset originates from a single biomedical journal, the findings reflect a specific disciplinary and editorial environment and cannot be assumed to generalize to other scientific fields. Disciplinary differences in reviewer expectations, communication styles, professional hierarchies, and the size and interconnectedness of reviewer communities may influence how reviewers respond to identity disclosure. Furthermore, the exclusion of rejected and withdrawn manuscripts introduces selection limitations, since the analysed reports correspond exclusively to manuscripts that eventually became published articles and for which review histories were publicly accessible. Consequently, the findings primarily characterize reviewing practices within a specific biomedical journal rather than Open Peer Review as a general system of scientific evaluation.

An additional limitation concerns the long-standing editorial culture of BMC Medicine. Reviewers and authors may have progressively adapted to the journal's disclosure requirements, potentially normalising publicly attributed peer review over time. Such institutional familiarity may reduce the behavioural differences between signed and anonymous reports observed in other editorial contexts. Furthermore, the reviewer pool may include researchers who regularly publish in or review for the journal and are therefore familiar with its editorial practices. The present study cannot determine whether the same reviewers would adopt similar linguistic practices when evaluating manuscripts for journals with different transparency policies or disciplinary norms.

Unlocking deeper structural insights will require moving beyond classical stylometrics toward advanced large language models capable of mapping argument architecture, rhetorical framing, and discourse functions. Future research should deploy these NLP techniques across multi-journal, cross-institutional datasets while controlling for reviewer- and editor-level attributes. Crucially, testing these frameworks across contrasting peer-review regimes will determine whether the minor linguistic impact of identity disclosure identified here constitutes a universal feature of scholarly assessment or merely an artifact of transparent editorial cultures.

The communicative imperatives of scientific critique ultimately exert a far stronger influence on review language than the visibility of the reviewer's name. Signing a review produces minor adjustments in politeness, yet the fundamental architecture of critical evaluation remains solid. These findings provide evidence that public availability and reviewer identity disclosure can be examined separately, and that linguistic indicators offer a complementary perspective for studying the organisation and communication of scholarly evaluation.

The findings have several potential applications for journal editors and scholarly publishers. First, the multidimensional analysis of review language provides a complementary means of monitoring peer-review practices beyond conventional indicators such as report length, editorial recommendations, and publication outcomes. In particular, linguistic indicators can help identify differences in reviewing styles across successive review rounds, reviewer disclosure conditions, and editorial policy periods.

Second, distinguishing between the public availability of review reports and the disclosure of reviewer identities can inform the design and evaluation of different Open Peer Review configurations. This distinction is relevant for publishers seeking to assess transparency policies without assuming that public attribution necessarily produces changes in reviewing behaviour.

Third, the observed associations between review language and subsequent scholarly attention suggest that peer-review reports may provide an additional source of information for studying the relationship between the evaluation process and the later dissemination of research. More broadly, the text-mining framework developed in this study could be adapted to other journals and disciplines to monitor changes in peer-review communication and compare editorial practices across different institutional settings.

These applications should, however, be understood as complementary to qualitative assessment and editorial judgement, since linguistic indicators do not directly measure the methodological quality of reviews or the intrinsic quality of the manuscripts evaluated.

Future research should extend this framework to multiple journals and scientific disciplines operating under different OPR configurations. Comparisons across journals with mandatory, voluntary, and anonymous review policies would help establish whether the observed linguistic patterns reflect general reviewer behaviour or journal-specific editorial cultures. In-depth interviews with reviewers and editors could also provide complementary evidence about the potential normalisation of transparency practices, reviewers' motivations for signing their reports, and their perceptions of accountability and professional risk. Finally, linking review language to independent assessments of methodological quality and editorial decisions would allow the relationship between linguistic characteristics and substantive evaluation outcomes to be investigated more directly.

| Objective | Analytical sample | Analysis |
| --- | --- | --- |
| **1. Differences by identity** | 5,637 | Welch's t-test and Cohen's d (Table 4) |
| **1. Within-article differences** | 2,051 reports; 716 articles | Fixed effects by DOI (Table 6) |
| **1. Between-reviewer variability** | 4,091 reports; 3,564 reviewers | Mixed models and ICC |
| **2. Evolution across rounds** | 2,828 pairs | Paired tests and between-group differences (Table 5) |
| **3. Subsequent impact** | 4,141 | Quartile comparisons and regression (Tables 7–8) |
| **3. Moderation by signature** | 2,087 | Interaction models (Table 9) |
| **4. Temporal evolution** | 5,247 | Time regression (Table 10) |
| **Descriptive (2021–2025)** | 8,844 reports (7,368 anonymous; 1,476 signed) | Distributions and frequencies (Tables 2–3) |

Note: Sample sizes refer to different observational units depending on the analytical objective (review reports, manuscripts, reviewer–manuscript pairs, or individual reviewers). The descriptive sample for 2021–2025 includes both signed and anonymous reports and is restricted to the first five complete calendar years following the introduction of voluntary reviewer identity disclosure. Sample sizes vary across analyses according to data availability and the specific inclusion criteria.

**Table 1.** Overview of analytical samples, statistical procedures and research objectives.

| Number of Rounds | Report Frequency (N) | Percentage (%) | Cumulative Percentage (%) |
| --- | --- | --- | --- |
| **1** | 2,809 | 31.76 | 31.76 |
| **2** | 4,968 | 56.17 | 87.94 |
| **3** | 933 | 10.55 | 98.48 |
| **4** | 124 | 1.40 | 99.89 |
| **5** | 10 | 0.11 | 100.00 |
| **Total** | **8,844** | **100.00** | — |

**Table 2.** Distribution of review rounds per reviewer–manuscript pair during the 2021–2025 period.

| Evaluation Year | Anonymous Reports (N) | Anonymous (%) | Signed Reports (N) | Signed (%) | Total Reports (N) |
| --- | --- | --- | --- | --- | --- |
| **2021** | 1,341 | 84.13 | 253 | 15.87 | 1,594 |
| **2022** | 1,811 | 86.16 | 291 | 13.84 | 2,102 |
| **2023** | 1,915 | 85.11 | 335 | 14.89 | 2,250 |
| **2024** | 1,795 | 80.13 | 445 | 19.87 | 2,240 |
| **2025** | 506 | 76.90 | 152 | 23.10 | 658 |
| **Total** | **7,368** | **83.31** | **1,476** | **16.69** | **8,844** |

**Table 3.** Distribution of signature disclosure status by evaluation year (2021–2025).

| Linguistic Dimension | Anonymous Mean (SD) | Signed Mean (SD) | Levene’s Test (p) | Welch’s t-test (p) | Effect Size (Cohen’s d) [95% CI] |
|---|---|---|---|---|---|
| **Sentiment (SENT)** | 0.6163 (0.6297) | 0.6745 (0.5885) | $< 0.0001$ | $t = -2.82$ ($p = 0.0049$) | -0.0935 [-0.1615, -0.0256] |
| **Diplomacy (DI)** | 2.1550 (1.1870) | 2.2029 (1.1578) | 0.7657 | $t = -1.19$ ($p = 0.2353$) | -0.0405 [-0.1084, 0.0274] |
| **Critical Balance (CBI)** | 1.3033 (0.6876) | 1.3404 (0.6986) | 0.2071 | $t = -1.54$ ($p = 0.1245$) | -0.0538 [-0.1218, 0.0141] |
| **Commitment (RCI)** | 1.0320 (0.3649) | 1.0668 (0.3867) | 0.0001 | $t = -2.63$ ($p = 0.0087$) | -0.0945 [-0.1624, -0.0265] |
| **Word Count (WC)** | 444.04 (311.58) | 454.25 (355.50) | 0.0016 | $t = -0.85$ ($p = 0.3972$) | -0.0319 [-0.0999, 0.0360] |
| **Review Depth (RDI)** | 0.0023 (0.0027) | 0.0022 (0.0029) | 0.8375 | $t = 0.62$ ($p = 0.5324$) | 0.0228 [-0.0452, 0.0907] |
| **Lexical Diversity (TTR)** | 0.5814 (0.0884) | 0.5853 (0.0932) | 0.1093 | $t = -1.20$ ($p = 0.2289$) | -0.0432 [-0.1111, 0.0248] |
| **Readability (LIX)** | 50.036 (6.5118) | 50.540 (7.9609) | 0.0122 | $t = -1.88$ ($p = 0.0597$) | -0.0742 [-0.1422, -0.0062] |

**Table 4.** Cross-sectional stylometric comparison of first-round review reports by disclosure regime ($N = 5{,}637$).

| Variable & Group | First-Round Mean | Final-Round Mean | Net Longitudinal Change (Δ) | Paired Within-Group Test (t; p-value) | Diff-in-Diff Contrast (Welch's t; p-value) | Contrast Magnitude (Cohen's d) [95% CI] |
|---|---|---|---|---|---|---|
| **Sentiment Polarity (SENT)** | | | | | | |
| Anonymous | 0.6357 | 0.7248 | +0.0891 | $t = 6.67$ ($p < 0.0001$) | $t = 0.41$ ($p = 0.6849$) | 0.0208 [-0.0826, 0.1243] |
| Signed | 0.7049 | 0.7804 | +0.0755 | $t = 2.46$ ($p = 0.0142$) | — | — |
| **Diplomacy Index (DI)** | | | | | | |
| Anonymous | 2.2618 | 1.4007 | -0.8611 | $t = -30.86$ ($p < 0.0001$) | $t = 0.62$ ($p = 0.5336$) | 0.0334 [-0.0700, 0.1369] |
| Signed | 2.3323 | 1.4254 | -0.9070 | $t = -13.29$ ($p < 0.0001$) | — | — |
| **Critical Balance Index (CBI)** | | | | | | |
| Anonymous | 1.2973 | 1.1185 | -0.1789 | $t = -12.45$ ($p < 0.0001$) | $t = -0.77$ ($p = 0.4434$) | -0.0426 [-0.1461, 0.0608] |
| Signed | 1.3191 | 1.1706 | -0.1485 | $t = -4.02$ ($p = 0.0001$) | — | — |
| **Commitment Index (RCI)** | | | | | | |
| Anonymous | 1.0362 | 1.0287 | -0.0076 | $t = -0.87$ ($p = 0.3817$) | $t = 0.99$ ($p = 0.3210$) | 0.0567 [-0.0468, 0.1601] |
| Signed | 1.0794 | 1.0474 | -0.0320 | $t = -1.39$ ($p = 0.1657$) | — | — |
| **Word Count (WC)** | | | | | | |
| Anonymous | 516.32 | 127.26 | -389.06 | $t = -62.88$ ($p < 0.0001$) | $t = 2.64$ ($p = 0.0085$) | 0.1589 [0.0554, 0.2625] |
| Signed | 575.19 | 136.27 | -438.92 | $t = -24.61$ ($p < 0.0001$) | — | — |
| **Review Depth Index (RDI)** | | | | | | |
| Anonymous | 0.002257 | 0.001971 | -0.000286 | $t = -3.00$ ($p = 0.0027$) | $t = -0.32$ ($p = 0.7473$) | -0.0167 [-0.1201, 0.0867] |
| Signed | 0.002251 | 0.002043 | -0.000208 | $t = -0.94$ ($p = 0.3485$) | — | — |
| **Lexical Diversity (TTR)** | | | | | | |
| Anonymous | 0.5583 | 0.7010 | +0.1427 | $t = 77.17$ ($p < 0.0001$) | $t = -0.25$ ($p = 0.8003$) | -0.0136 [-0.1170, 0.0899] |
| Signed | 0.5540 | 0.6979 | +0.1439 | $t = 31.80$ ($p < 0.0001$) | — | — |
| **Readability (LIX)** | | | | | | |
| Anonymous | 49.451 | 51.311 | +1.8603 | $t = 12.70$ ($p < 0.0001$) | $t = 2.60$ ($p = 0.0097$) | 0.1336 [0.0301, 0.2371] |
| Signed | 49.662 | 50.567 | +0.9047 | $t = 2.68$ ($p = 0.0077$) | — | — |

**Table 5.** Longitudinal stylometric trajectory analysis across review rounds and Difference-in-Differences (Diff-in-Diff) contrast ($N = 2,828$ complete reviewer–manuscript pairs: 2,406 anonymous and 422 signed). Note: The Diff-in-Diff Welch's t-test and Cohen's d evaluate whether the net longitudinal shift ($\Delta$) differs significantly between anonymous and signed disclosure regimes.

| Dependent Variable | Pooled OLS Regression: Signature Coeff. (SE; p) | Manuscript Fixed Effects (DOI): Signature Coeff. (SE; p) | Fixed Effects + Word Count Control log(WC): Signature Coeff. (SE; p) |
| --- | --- | --- | --- |
| **Sentiment (SENT)** | 0.0482 (0.0263; $p = 0.0670$) | 0.0550 (0.0318; $p = 0.0838$) | 0.0547 (0.0317; $p = 0.0850$) |
| **Diplomacy (DI)** | 0.0727 (0.0488; $p = 0.1372$) | 0.0272 (0.0631; $p = 0.6670$) | 0.0309 (0.0600; $p = 0.6070$) |
| **Critical Balance (CBI)** | 0.0024 (0.0297; $p = 0.9345$) | -0.0143 (0.0374; $p = 0.7014$) | -0.0144 (0.0374; $p = 0.7010$) |
| **Commitment (RCI)** | 0.0287 (0.0166; $p = 0.0835$) | 0.0197 (0.0206; $p = 0.3403$) | 0.0199 (0.0206; $p = 0.3340$) |
| **Word Count (WC)** | 16.265 (14.133; $p = 0.2502$) | 1.9620 (18.475; $p = 0.9155$) | — |
| **Review Depth (RDI)** | -0.0000 (0.0001; $p = 0.8506$) | -0.0001 (0.0002; $p = 0.4380$) | -0.0001 (0.0002; $p = 0.4240$) |
| **Lexical Diversity (TTR)** | -0.0010 (0.0039; $p = 0.7885$) | 0.0032 (0.0050; $p = 0.5235$) | 0.0022 (0.0022; $p = 0.3060$) |
| **Readability (LIX)** | 0.2829 (0.3387; $p = 0.4039$) | 0.1707 (0.3983; $p = 0.6684$) | 0.1613 (0.3967; $p = 0.6840$) |

**Table 6.** Estimation of signature bias: Pooled OLS models vs. within-manuscript fixed-effects specifications by DOI ($N = 2,051$ reports across 716 articles).

| Impact Dimension & Variable | Q1 Mean (Low Impact) | Q4 Mean (High Impact) | Mean Difference (Δ) | Welch's t-test (p-value) | Cohen's d |
|---|---|---|---|---|---|
| **Mendeley Readers Quartile** | | | | | |
| Sentiment Polarity (SENT) | 0.5867 | 0.6247 | +0.0379 | $t = 1.749$ ($p = 0.0804$) | 0.077 |
| Diplomacy Index (DI) | 2.1425 | 2.2633 | +0.1208 | $t = 3.133$ ($p = 0.0018$) | 0.138 |
| Critical Balance Index (CBI) | 1.2872 | 1.2533 | -0.0338 | $t = -1.677$ ($p = 0.0937$) | -0.074 |
| Commitment Index (RCI) | 1.0380 | 1.0225 | -0.0155 | $t = -1.387$ ($p = 0.1657$) | -0.061 |
| Word Count (WC) | 428.50 | 521.86 | +93.36 | $t = 8.323$ ($p < 0.0001$) | 0.366 |
| Review Depth Index (RDI) | 0.0024 | 0.0020 | -0.0004 | $t = -4.663$ ($p < 0.0001$) | -0.204 |
| Lexical Diversity (TTR) | 0.5847 | 0.5591 | -0.0256 | $t = -8.830$ ($p < 0.0001$) | -0.388 |
| Readability (LIX) | 50.0121 | 48.7609 | -1.2511 | $t = -5.844$ ($p < 0.0001$) | -0.256 |
| **Altmetric Attention Score Quartile** | | | | | |
| Sentiment Polarity (SENT) | 0.6249 | 0.6143 | -0.0106 | — | — |
| Diplomacy Index (DI) | 2.1142 | 2.2808 | +0.1666 | — | — |
| Critical Balance Index (CBI) | 1.2662 | 1.2548 | -0.0114 | — | — |
| Commitment Index (RCI) | 1.0502 | 1.0248 | -0.0254 | — | — |
| Word Count (WC) | 444.34 | 508.60 | +64.26 | — | — |
| Review Depth Index (RDI) | 0.002382 | 0.001979 | -0.000403 | — | — |
| Lexical Diversity (TTR) | 0.5780 | 0.5604 | -0.0175 | — | — |
| Readability (LIX) | 49.8308 | 48.9849 | -0.8459 | — | — |
| **Academic Citations Quartile** | | | | | |
| Sentiment Polarity (SENT) | 0.6174 | 0.5887 | -0.0287 | — | — |
| Diplomacy Index (DI) | 2.2370 | 2.1711 | -0.0659 | — | — |
| Critical Balance Index (CBI) | 1.2908 | 1.2492 | -0.0416 | — | — |
| Commitment Index (RCI) | 1.0602 | 1.0117 | -0.0485 | — | — |
| Word Count (WC) | 448.24 | 480.56 | +32.32 | $t = 2.94$ ($p = 0.0033$) | 0.129 |
| Review Depth Index (RDI) | 0.002255 | 0.002136 | -0.000120 | — | — |
| Lexical Diversity (TTR) | 0.5795 | 0.5668 | -0.0127 | $t = -4.27$ ($p < 0.0001$) | -0.187 |
| Readability (LIX) | 50.2275 | 49.2260 | -1.0015 | $t = -4.64$ ($p < 0.0001$) | -0.203 |

**Table 7.** Stylometric comparison across impact extremes (aggregated at the article level for the first review report). Note: The reported contrasts evaluate differences between manuscripts assigned to the lowest impact quartile (Q1) and those classified within the highest impact quartile (Q4). Em-dashes (—) denote cases in which the corresponding indicator did not exhibit statistically significant parametric variation between the two quartile groups.

| Dependent Variable (Y) | $\beta$ log(Altmetric) (p-value) | $\beta$ log(Mendeley) (p-value) | $\beta$ Report Length (p-value) | $\beta$ Signed Proportion (p-value) | Overall Model Contrast (F-statistic) | Coefficient of Determination ($R^2$) |
|---|---|---|---|---|---|---|
| **Sentiment Polarity (SENT)** | -0.0155 (0.011) | 0.0217 (0.035) | 0.0345 (0.025) | 0.0693 (0.022) | $F(2, 4112) = 3.89$ ($p = 0.0204$) | 0.0640 |
| **Diplomacy Index (DI)** | 0.0301 (0.003) | 0.0093 (0.611) | 0.5461 ($<0.0001$) | 0.0370 (0.504) | $F(2, 4112) = 6.30$ ($p = 0.0019$) | 0.1475 |
| **Critical Balance Index (CBI)** | -0.0008 (0.887) | 0.0268 (0.015) | 0.0027 (0.858) | 0.0174 (0.610) | $F(2, 4112) = 3.54$ ($p = 0.0291$) | 0.0197 |
| **Commitment Index (RCI)** | -0.0055 (0.103) | 0.0054 (0.318) | — | — | — | 0.0140 |
| **Report Length (WC)** | 4.6296 (0.148) | 27.3893 ($<0.0001$) | — | 52.0612 (0.003) | $F(2, 4113) = 20.06$ ($p < 0.0001$) | 0.0642 |
| **Review Depth Index (RDI)** | -0.0000 (0.088) | -0.0000 (0.259) | — | — | — | 0.1090 |
| **Lexical Diversity (TTR)** | -0.0006 (0.094) | 0.0028 ($<0.0001$) | -0.1086 ($<0.0001$) | 0.0016 (0.421) | $F(2, 4112) = 7.53$ ($p = 0.0005$) | 0.7764 |
| **Readability (LIX)** | -0.0512 (0.386) | 0.1763 (0.107) | -1.1735 ($<0.0001$) | 0.2728 (0.403) | $F(2, 4112) = 1.31$ ($p = 0.2702$) | 0.0581 |

**Table 8.** Robust multiple regression models at the manuscript level predicting post-publication impact metrics (N = 4,141). Note: Predictor coefficients ($\beta$) reflect standard robust estimations against logarithmic transformations of altmetric attention and Mendeley readership. Em-dashes (—) indicate excluded predictors to prevent endogeneity or multicollinearity within specific models.

| **Dependent Variable (Y)** | **$\beta$ Signature × log(Mendeley) (p-value)** | **$\beta$ log(Mendeley) (p-value)** | **Wald Test (F-statistic; p-value)** | **Coefficient of Determination ($R^2$)** |
| --- | --- | --- | --- | --- |
| **Sentiment Polarity (SENT)** | 0.0066 (0.3530) | 0.0445 (0.0020) | $F(1, 2076) = 0.86$ ($p = 0.3527$) | 0.0239 |
| **Diplomacy Index (DI)** | 0.0069 (0.5825) | 0.0009 (0.9700) | $F(1, 2076) = 0.30$ ($p = 0.5825$) | 0.1249 |
| **Critical Balance Index (CBI)** | 0.0159 (0.0491) | 0.0359 (0.0390) | $F(1, 2076) = 3.88$ ($p = 0.0491$) | 0.0143 |
| **Commitment Index (RCI)** | 0.0074 (0.0671) | 0.0060 (0.4520) | $F(1, 2076) = 3.36$ ($p = 0.0671$) | 0.0114 |
| **Report Length (WC)** | 10.1030 (0.0104) | 28.0687 (<0.0001) | $F(1, 2077) = 6.58$ ($p = 0.0104$) | 0.0478 |
| **Review Depth Index (RDI)** | 0.0000 (0.7380) | -0.0000 (0.8630) | $F(1, 2076) = 0.52$ ($p = 0.4717$) | 0.1076 |
| **Lexical Diversity (TTR)** | 0.0007 (0.1280) | 0.0022 (0.0160) | $F(1, 2076) = 2.31$ ($p = 0.1283$) | 0.7857 |
| **Readability (LIX)** | 0.1519 (0.0330) | 0.2518 (0.0780) | $F(1, 2076) = 4.55$ ($p = 0.0330$) | 0.0461 |

**Table 9.** Multiple linear regression models evaluating interaction terms between majority signature disclosure status and Mendeley readership impact ($N = 2,087$). Note: Predictor coefficients ($\beta$) estimate the moderation effect of open identity on the relationship between stylometric features and post-publication academic readership.

| **Independent Variable** | **Sentiment (SENT) $\beta$ (p-value)** | **Diplomacy (DI) $\beta$ (p-value)** | **Critical Balance (CBI) $\beta$ (p-value)** | **Word Count (WC) $\beta$ (p-value)** | **Readability (LIX) $\beta$ (p-value)** |
| --- | --- | --- | --- | --- | --- |
| **Publication Year** | 0.0185 (< 0.0001) | 0.0310 (< 0.0001) | 0.0107 (< 0.0001) | 4.0297 (0.0003) | 0.0034 (0.8890) |
| **Funding Status (Yes)** | 0.0501 (0.0240) | 0.0812 (0.0850) | 0.0150 (0.4500) | 50.702 (< 0.0001) | -0.4566 (0.1010) |
| **Model Fit ($R^2$)** | 0.0145 | 0.0189 | 0.0095 | 0.0120 | 0.0062 |

**Table 10.** Diachronic evolution of voluntarily signed first-round review reports (2003–2025; $N = 5,247$).